\pdfoutput=1
\documentclass[10pt,cameraready]{ieeeconf}

\usepackage{booktabs}
\usepackage{multirow}
\usepackage{colortbl}
\usepackage{xcolor}
\usepackage[normalem]{ulem}
\usepackage{amssymb}
\usepackage{amsthm}
\usepackage{pifont}

\newcommand{\cmark}{\ding{51}}
\newcommand{\xmark}{\textcolor{black!45}{\ding{55}}}
\newcommand{\xred}{\textcolor{ORRed}{\ding{55}}}

\renewcommand{\dbltopfraction}{0.88}
\renewcommand{\textfraction}{0.08}
\renewcommand{\dblfloatpagefraction}{0.80}
\definecolor{ORRowTint}{HTML}{EEF5FC}
\definecolor{ORRed}{HTML}{B91C1C}

\newtheorem{proposition}{Proposition}

\newcommand{\NumPoolN}{12{,}404} 
\newcommand{\NumPoolQ}{6{,}202} 
\newcommand{\NumPoolV}{2{,}614} 
\newcommand{\NumWSN}{3{,}168} 
\newcommand{\NumVHN}{1{,}837} 
\newcommand{\NumSotaN}{10{,}010} 
\newcommand{\NumLongN}{376} 
\newcommand{\NumPiALow}{61.9} 
\newcommand{\NumPiAHigh}{77.8} 
\newcommand{\NumRhoLow}{47.5} 
\newcommand{\NumRhoHigh}{85.9} 
\newcommand{\NumFMin}{0.76} 
\newcommand{\NumFMaxNear}{1.20} 
\newcommand{\NumFNearCnt}{8/9} 
\newcommand{\NumFShallowMC}{1.42} 
\newcommand{\NumSurgeLow}{1.94} 
\newcommand{\NumSurgeHigh}{10.60} 
\newcommand{\NumLogNMin}{+1.23} 
\newcommand{\NumLogNMax}{+2.36} 
\newcommand{\NumLogWMin}{-0.93} 
\newcommand{\NumLogWMax}{-0.01} 
\newcommand{\NumPoolPasDelta}{-0.23} 
\newcommand{\NumPoolPasFus}{52.53} 
\newcommand{\NumPoolRawDelta}{+1.27} 
\newcommand{\NumPoolFusDelta}{+1.00} 
\newcommand{\NumPoolKV}{0.835} 
\newcommand{\NumPoolWithin}{99.8} 
\newcommand{\NumMcPoolFusDelta}{+0.97} 
\newcommand{\NumMcPoolKV}{0.862} 
\newcommand{\NumQPoolRawDelta}{+2.10} 
\newcommand{\NumQPoolFusDelta}{+1.03} 
\newcommand{\NumQPoolKV}{0.807} 
\newcommand{\NumUnifAllN}{6{,}842} 
\newcommand{\NumUnifAllSymDirect}{+0.66} 
\newcommand{\NumSnapSixtyDelta}{+0.95} 
\newcommand{\NumSnapFortyDelta}{+0.82} 
\newcommand{\NumFortyEightDense}{62.33} 
\newcommand{\NumFortyEightRaw}{63.91} 
\newcommand{\NumFortyEightGForty}{64.24} 
\newcommand{\NumFortyEightGFortyDelta}{+1.91} 
\newcommand{\NumFortyEightKV}{0.742} 
\newcommand{\NumLongDense}{50.27} 
\newcommand{\NumLongPas}{51.06} 
\newcommand{\NumLongBaseFus}{52.93} 
\newcommand{\NumLongGuardFus}{54.79} 
\newcommand{\NumLongGuardDelta}{+4.52} 
\newcommand{\NumLongGuardKV}{0.449} 
\newcommand{\NumLongGuardFallback}{67.8} 
\newcommand{\NumLongAppendFus}{54.52} 
\newcommand{\NumLongAppendKV}{1.214} 
\newcommand{\NumLongStatelessRaw}{49.20} 
\newcommand{\NumLongStatelessFus}{53.99} 
\newcommand{\NumAOneHundDenseBase}{2.05} 
\newcommand{\NumAOneHundDenseHigh}{3.14} 
\newcommand{\NumAOneHundSpdLow}{1.08} 
\newcommand{\NumAOneHundSpdHigh}{1.24} 
\newcommand{\NumAOneHundGSpdHigh}{1.40} 
\newcommand{\NumCmpLow}{6.4} 
\newcommand{\NumCmpHigh}{9.3} 
\newcommand{\NumMTMaxSpd}{1.286} 
\newcommand{\NumMTQwenSpd}{1.105} 
\newcommand{\NumMTQwenVRAMSave}{0.71} 
\newcommand{\NumQThreeVHFullFus}{55.42} 
\newcommand{\NumQThreeVHFullDelta}{+1.69} 
\newcommand{\NumQThreeVHFullKV}{0.649} 
\newcommand{\NumQThreeSpdVH}{1.42} 
\newcommand{\NumQThreeSpdDO}{1.73} 
\newcommand{\NumQThreeTokCutVH}{43.1} 
\newcommand{\NumQThreeTokCutDO}{56.4} 
\newcommand{\NumConfWithinHarm}{12/12} 
\newcommand{\NumConfWithinTrig}{11/12} 
\newcommand{\NumConfWSVH}{6/6} 
\newcommand{\NumConfVHWS}{3/6} 

\title{OmniRefill: Reclaiming Audio KV Budgets for Active Visual Refilling in Omni-Modal Videos}

\makeatletter
\@namedef{ieeeconf@affiliationmark@eq}{*}
\@namedef{ieeeconf@affiliationmark@corr}{\unexpanded{\dag}}
\renewcommand{\ieeeconf@printtitleblock}{%
  \ieeeconf@printauthors
  \vskip 0.55\baselineskip
  \ieeeconf@printaffiliations
}
\renewcommand{\ieeeconf@@maketitle}{%
  \newpage
  \vskip 0.35\baselineskip
  \centering
  {\huge \@title\par}
  \vskip 0.65\baselineskip
  \ieeeconf@printtitleblock
  \vskip 0.95em
}
\makeatother

\addauthor{Zhiruo Zhou}{1,2,eq}
\addauthor{Zelin Li}{1,eq,corr}
\addauthor{Xiwen Chen}{1,3,eq}
\addauthorbreak{Kangkang Dong}{1}
\addauthor{Xiaojun Zhu}{1}
\addauthor{Houde Liu}{1,corr}

\addaffiliation{1}{Tsinghua University}
\addaffiliation{2}{Wuhan University of Technology}
\addaffiliation{3}{Shanghai Jiao Tong University}

\firstcolumnfootnote{\raggedright\textsuperscript{*}Equal contribution. \textsuperscript{\dag}Corresponding authors.\\\texttt{zhiruozhou\_262618@whut.edu.cn}}

\begin{document}

\maketitle

\begin{abstract}
Unified omni-modal language models store dense audio streams and sparse video frames in a shared key-value (KV) cache.
Existing training-free compressors only prune cached tokens and cannot recover missed visual details.
Across three model generations, white-box probes and random-eviction controls reveal the bottleneck: audio tokens occupy \NumPiALow\% to \NumPiAHigh\% of audio-visual slots and proportionally crowd out visual attention.
To reverse this trade-off, we propose OmniRefill, a training-free framework for active KV budget reallocation.
OmniRefill drops low-importance audio tokens in place, refills freed slots with dense local frames in monotonic order, and merges global and local predictions via inverse-entropy fusion.
Across three benchmarks, OmniRefill surpasses full-KV accuracy at \NumPoolKV$\times$ active KV and gains \NumLongGuardDelta{} points on long videos using only \NumLongGuardKV$\times$ KV.
It also outperforms three recent omni-modal compressors across all twelve matched-budget settings and accelerates a 30B MoE cascade by \NumQThreeSpdVH$\times$--\NumQThreeSpdDO$\times$ with comparable accuracy.
\end{abstract}

\begin{IEEEkeywords}
Omni-modal language models, KV cache compression, active visual refilling, audio-visual reasoning.
\end{IEEEkeywords}

\section{Introduction}
\label{sec:intro}

A unified omni-modal large language model (OLM), such as MiniCPM-o 4.5~\cite{minicpmo45}, Qwen2.5-Omni~\cite{qwen25omni}, or Qwen3-Omni~\cite{qwen3omni}, processes synchronized audio and video in one Transformer context.
As videos get longer, dense audio tokens grow linearly while visual streams sample only sparse keyframes.
Sharing one key-value (KV) cache makes standard inference keep redundant audio tokens and miss brief visual cues.

To control cache growth, recent training-free compressors prune multimodal tokens~\cite{snapkv,omnizip,omniscope,seats}, and learnable methods add lightweight pruning modules~\cite{omnisift}.
Despite different scoring rules, both approaches remain strictly passive.
They drop cached tokens without adding new visual details into freed slots, often trading accuracy for memory under tight budgets.
More importantly, passive pruning leaves a key question open: why does audio take up most audio-visual attention?

We study this question across three OLM generations covering dense, native-interleaved, and sparse mixture-of-experts (MoE) architectures.
White-box probes on 200 videos reveal \emph{audio token-share inflation}.
Across all probed layers, audio occupies \NumPiALow\% to \NumPiAHigh\% of audio-visual KV slots.
Correspondingly, it absorbs \NumRhoLow\% to \NumRhoHigh\% of intra-modality attention.
Yet the ratio of attention share to token share, called the flooding index $F$, stays near 1 in \NumFNearCnt{} depth probes.
Lowering audio share to 26\%--39\% via active refilling or matched random eviction raises mid-to-deep visual attention mass, while white-box ranking preserves key audio anchors.

\begin{figure*}[t]
  \centering
  \includegraphics[width=0.97\textwidth]{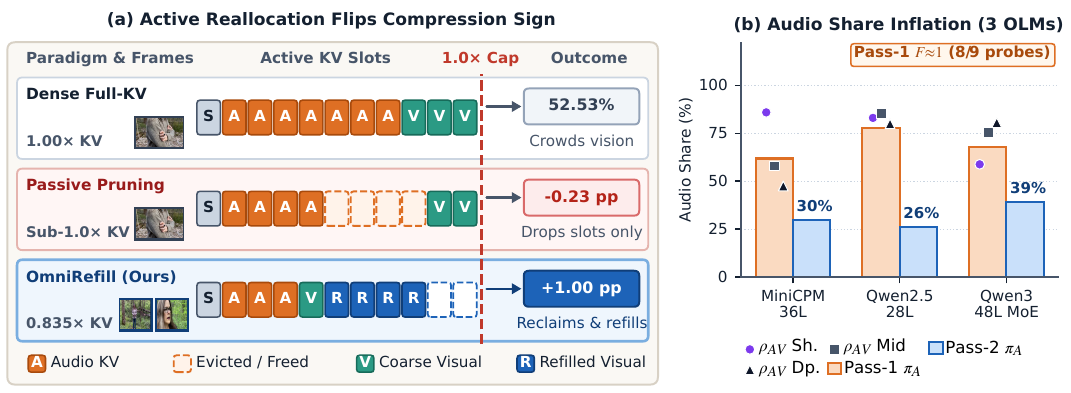}
  \caption{Motivation and diagnosis. (a) Dense Full-KV crowds vision and Passive Pruning drops tokens without recovery, while OmniRefill reclaims audio slots to refill local frames. (b) Across three OLMs, Pass-1 audio attention tracks audio token share and drops sharply after refilling.}
  \label{fig:diag}
\end{figure*}

Guided by this finding, we shift training-free KV management from passive pruning to active reallocation, as previewed in Fig.~\ref{fig:diag}(a).
We implement this idea in \textbf{OmniRefill}, which reclaims redundant audio slots and refills them with dense local video frames.
From one coarse pass, OmniRefill uses sink-normalized differential saliency to locate key moments, compacts low-importance tokens in place, and appends local frames under monotonic rotary indices~\cite{roformer}.
Without retraining, active KV stays within $1.0\times$ on \NumPoolWithin\% of queries, followed by parameter-free fusion and a two-stage MoE cascade.

Our contributions are three-fold:
\begin{itemize}
  \item \textbf{Cross-modal diagnosis.} White-box probes and random-eviction controls across three OLM generations show that audio token-share inflation drives visual starvation, with count shifts yielding the positive log-ratio gain.
  \item \textbf{Active KV reallocation.} OmniRefill replaces passive pruning with in-place audio reclamation, monotonic refilling, and parameter-free fusion within a $1\times$ budget.
  \item \textbf{Cross-scale verification.} Across three benchmarks, four compressors, long videos, and a 30B MoE cascade, active refilling boosts accuracy under compressed KV while reducing multi-turn and reasoning latency.
\end{itemize}

\section{Related Work}
\label{sec:related}

\textbf{Multimodal KV Compression.}
Text KV compressors preserve attention sinks and heavy hitters~\cite{streamingllm,h2o,snapkv}, while vision-language pruning drops early spatial tokens~\cite{fastv}.
Similarly, streaming video caches merge redundant frames~\cite{infinipotv}, and speech pruning filters low-context audio~\cite{speechprune}.
Extending this line to omni-modal streams, recent methods decouple audio and video tokens: OmniZip~\cite{omnizip}, OmniScope~\cite{omniscope}, and SEATS~\cite{seats} are training-free, while OmniSIFT~\cite{omnisift} learns pruning via straight-through estimation.
Recent budget-split works separate audio and video via modality-local ranking~\cite{macer,omnifocus} or dual streaming caches~\cite{omnimem}, while A-PACK~\cite{apack} defers audio pruning due to high per-token audio sensitivity and OutRo~\cite{outro} studies decoding sinks without pruning.
Yet these pruning methods still operate on one fixed coarse input and cannot recover missed visual details.
OmniRefill instead keeps salient audio anchors while reinvesting redundant slots into local high-density visual frames.

\textbf{Active Visual Search and Test-Time Allocation.}
Guided visual search crops salient image regions~\cite{vstar,vicrop}, while tree search~\cite{videotree} and omni-modal agents~\cite{omniagent} re-encode long videos statelessly across multiple rounds.
Closer to cache reuse, Kamera~\cite{kamera} reuses prior multimodal KV chunks across look-backs, and conformal risk control~\cite{crc} calibrates finite-sample thresholds.
Unlike stateless search or chunk reuse, OmniRefill compacts audio KV in place to append new visual frames within $1.0\times$ KV.

\section{Audio Inflation and OmniRefill}
\label{sec:method}

\subsection{Diagnosing Audio Token-Share Inflation}
\label{sec:diag}

Consider an OLM context split into audio tokens $\mathcal{I}_A$, visual tokens $\mathcal{I}_V$, and structural tokens $\mathcal{I}_S$, with non-empty counts $N_A{=}|\mathcal{I}_A|$ and $N_V{=}|\mathcal{I}_V|$.
From the final query token of the initial coarse prefill (Pass-1), let $M_A$ and $M_V$ denote head-averaged attention masses over $\mathcal{I}_A$ and $\mathcal{I}_V$, giving per-token means $w_A{=}M_A/N_A$ and $w_V{=}M_V/N_V$.
We quantify modality imbalance via audio token share $\pi_A$, audio attention share $\rho_{AV}$, and flooding index $F$:
\begin{equation}
  \pi_A = \frac{N_A}{N_A + N_V}, \quad
  \rho_{AV} = \frac{M_A}{M_A + M_V}, \quad
  F = \frac{\rho_{AV}}{\pi_A}.
  \label{eq:flooding}
\end{equation}
By construction, $F{=}1$ when $w_A{=}w_V$, while per-token audio bias pushes $F$ toward $1/\pi_A$ (App.~\ref{app:impl}).

To separate these causes, we probe shallow, middle, and deep layers across 36-layer MiniCPM-o 4.5, 28-layer Qwen2.5-Omni-7B, and 48-layer Qwen3-Omni-30B-A3B on 200 Video-Holmes queries~\cite{videoholmes}.
Figure~\ref{fig:diag}(b) reveals audio token-share inflation across three model generations.
Across all probed layers, audio occupies \NumPiALow\% to \NumPiAHigh\% of audio-visual KV slots.
Correspondingly, it absorbs \NumRhoLow\% to \NumRhoHigh\% of intra-modality attention.
Yet per-sample mean $F$ stays in [\NumFMin{}, \NumFMaxNear{}] across \NumFNearCnt{} probes.
Only shallow MiniCPM layer L5 rises modestly to $F{=}\NumFShallowMC$.

When the active refilling pass (Pass-2) reclaims redundant audio slots and appends visual frames, audio token share falls to 26\%--39\% and the visual-to-audio attention ratio surges across all nine probes.
Because $M_V/M_A = (N_V/N_A)(w_V/w_A)$, this log-ratio gain decomposes into count and unit-weight shifts:
\begin{equation}
  \ln \frac{(M_V/M_A)_2}{(M_V/M_A)_1}
  = \underbrace{\ln \frac{(N_V/N_A)_2}{(N_V/N_A)_1}}_{\Delta \ln N \text{ (budget shift)}}
  + \underbrace{\ln \frac{(w_V/w_A)_2}{(w_V/w_A)_1}}_{\Delta \ln w \text{ (unit weight)}}.
  \label{eq:decomp}
\end{equation}
At the final query readout across nine probes, the ratio of mean $M_V/M_A$ surges \NumSurgeLow$\times$--\NumSurgeHigh$\times$, and absolute $M_V$ rises in eight of nine probes including every mid-to-deep layer.
Positive token-budget shifts drive this recovery, spanning $\mathbb{E}[\Delta\ln N] \in [\NumLogNMin, \NumLogNMax]$.
Meanwhile, unit-weight shifts turn negative in every probe, spanning $\mathbb{E}[\Delta\ln w] \in [\NumLogWMin, \NumLogWMax]$, because evicting low-weight audio tokens raises the mean weight $w_A$ of surviving audio.

\begin{figure*}[t]
  \centering
  \includegraphics[width=0.97\textwidth]{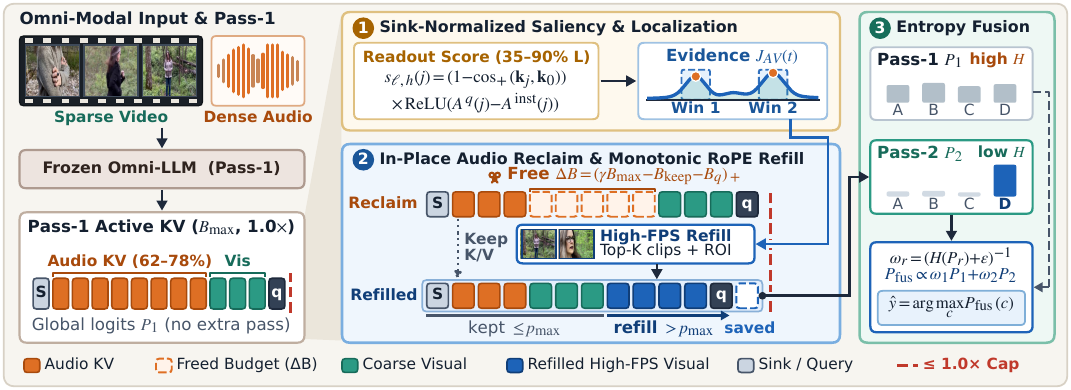}
  \caption{Overview of OmniRefill. Left: Pass-1 prefill exposes audio token-share inflation in the shared KV cache. Right: Step~1 computes readout-only sink-normalized saliency $s_{\ell,h}(j)$ to localize Top-$K$ spans via $J_{AV}(t)$. Step~2 reclaims audio slots in place to refill local high-FPS frames under monotonic 1D/3D RoPE. Step~3 applies inverse-entropy fusion.}
  \label{fig:method}
\end{figure*}

To separate token count from selection quality, a matched-$\pi_A$ random-eviction control drops audio uniformly to each query's exact OmniRefill $\pi_A$.
Nine-probe decompositions in App.\ Fig.~\ref{fig:supp_diag_decomp} and Table~\ref{tab:supp_diag} show that random eviction recovers nearly identical visual mass $M_V$, isolating count relief as the primary driver.
White-box ranking keeps $F_{\text{WB}} > F_{\text{Rand}}$ in all nine probes, concentrating surviving audio on key cues.

\subsection{Active Cross-Modal KV Reallocation}
\label{sec:reallocation}

Figure~\ref{fig:method} runs OmniRefill on frozen weights in three stages, with Step~2 unifying reclamation and refilling (App.~\ref{app:impl}).

\textbf{1) Sink-Normalized Differential Saliency.}
Because Pass-1 attention over budget $B_{\max}$ is skewed by structural sinks~\cite{streamingllm,outro}, we adopt differential noise cancellation~\cite{difftransformer}.
Expanding grouped-query KV heads to query head $h$, we suppress sink-aligned keys and score each token $j \in \mathcal{I}_A \cup \mathcal{I}_V$ per layer $\ell$ and head $h$:
\begin{equation}
  s_{\ell,h}(j) = \bigl(1{-}\cos_{+}(\mathbf{k}_j,\mathbf{k}_0)\bigr)\mathrm{ReLU}\!\bigl(A^{q}(j){-}A^{\text{inst}}(j)\bigr),
  \label{eq:saliency}
\end{equation}
where $\mathbf{k}_0$ is the initial sink key, $\cos_{+}(\cdot){=}\max(0,\cos(\cdot))$, $A^{q}(j)$ is mean query-tail attention, and $A^{\text{inst}}(j)$ is mean post-media task-instruction attention over all preceding media keys in one pass ($\ell,h$ suppressed).
Aggregating over layers $\ell \in [\lfloor 0.35L\rfloor, \lfloor 0.90L\rfloor)$ forms audio-to-visual discrepancy $\Delta_{A \to V}(t)$ and joint evidence $J_{AV}(t)$ for Top-$K$ ($K{\le}3$) spans.

\textbf{2) In-Place KV Reclamation.}
Using these scores under cap $\gamma \le 1.0$, attention sinks and structural tokens $\mathcal{I}_S$ stay intact.
Within $\mathcal{I}_A$ and coarse $\mathcal{I}_V$, OmniRefill keeps top-$s_{\ell,h}(j)$ peaks and 25\% uniform anchors at defaults $k_A{=}0.25, k_V{=}0.65$, scaling both for $\gamma < 1.0$ with span deduplication (App.~\ref{app:impl}).
Compaction keeps $B_{\text{keep}}$ multimodal entries and $B_{\text{query}}$ immutable suffix tokens.
This frees $\Delta B = \max(0, \lfloor\gamma B_{\max}\rfloor - B_{\text{keep}} - B_{\text{query}})$ slots in place.

\textbf{3) Monotonic 1D/3D RoPE Visual Refilling.}
With $\Delta B$ freed, OmniRefill decodes local high-frame-rate (high-FPS) frames and peak-aligned 2D region-of-interest (ROI) crops per span, falling back to full frames if re-anchored timestamps drift over 3.0\,s.
Up to $\Delta B$ visual tokens append from cache slot index $B_{\text{keep}}$, shifting all $(t,h,w)$ axes uniformly past $p_{\max}{+}1$ on multimodal 3D Rotary Position Embedding (3D M-RoPE) backbones to preserve frame layout and cross-pass order.
This preserves autoregressive RoPE monotonicity~\cite{roformer} without re-encoding kept keys, meeting $\le B_{\max}$ on \NumPoolWithin\% of main $\gamma{=}1.0$ queries and 100\% on Qwen.

\textbf{4) Parameter-Free Inverse-Entropy Fusion.}
Because Pass-1 retains global context while Pass-2 resolves local detail, we combine both option distributions $P_1, P_2$ over $\mathcal{C}$ via Shannon entropy $H(P) = -\sum_{c \in \mathcal{C}} P(c)\ln P(c)$:
\begin{equation}
  P_{\text{fus}} = \frac{\omega_1 P_1 + \omega_2 P_2}{\omega_1 + \omega_2}, \quad
  \omega_r = \frac{1}{H(P_r) + \varepsilon},
  \label{eq:fusion}
\end{equation}
for $r \in \{1, 2\}$ with $\varepsilon{=}10^{-3}$, a training-free heuristic assigning higher weight to sharper option distributions.

\begin{table*}[t]
\centering
\caption{Full-scale accuracy (\%) and KV evaluation (Panel~A) with zero-ROI localization control (Panel~B). Pas.\ denotes Passive Eviction, Pas.+P1 fuses Passive with Pass-1, $G$ counts unique videos, and Refill Tok lists mean OmniRefill/Uniform tokens.}
\label{tab:main}
\footnotesize
\setlength{\tabcolsep}{4.5pt}
\begin{tabular}{@{}llccccccccc@{}}
\toprule
\multicolumn{11}{@{}l}{\textbf{Panel A: Main Results Against Dense Full-KV and Passive Eviction Across Three Benchmarks}} \\
\midrule
 & & & \multicolumn{3}{c}{Baselines} & \multicolumn{5}{c}{\textbf{OmniRefill (Ours)}} \\
\cmidrule(lr){4-6}\cmidrule(lr){7-11}
Backbone & Benchmark & $N$ & Dense $\uparrow$ & Pas.\ $\uparrow$ & Pas.+P1 $\uparrow$ & Raw $\uparrow$ & $\Delta_{\text{Raw}}$ & Fus.\ $\uparrow$ & $\Delta_{\text{Fus}}$ & KV $\downarrow$ \\
\midrule
\multirow{4}{*}{MiniCPM-o 4.5} & WorldSense & 3{,}168 & 51.33 & 51.33 & 51.48 & \underline{51.89} & +0.57 & \textbf{52.34} & +1.01 & 0.866$\times$ \\
 & Video-Holmes & 1{,}837 & 61.02 & 60.97 & 61.08 & \underline{61.40} & +0.38 & \textbf{61.95} & +0.93 & 0.777$\times$ \\
 & Daily-Omni (16f) & 1{,}197 & 74.85 & \underline{75.27} & 75.10 & 75.02 & +0.17 & \textbf{75.77} & +0.92 & 0.984$\times$ \\
 & \textit{Backbone Pool} & 6{,}202 & 58.74 & 58.80 & 58.88 & \underline{59.17} & +0.44 & \textbf{59.71} & +0.97 & 0.862$\times$ \\
\midrule
\multirow{4}{*}{Qwen2.5-Omni-7B} & WorldSense & 3{,}168 & 44.60 & 44.07 & 44.19 & \textbf{47.03} & +2.43 & \underline{45.93} & +1.33 & 0.798$\times$ \\
 & Video-Holmes & 1{,}837 & 43.06 & 42.57 & \underline{43.44} & \textbf{44.15} & +1.09 & 43.39 & +0.33 & 0.753$\times$ \\
 & Daily-Omni (16f) & 1{,}197 & 55.89 & 55.30 & 55.64 & \textbf{58.65} & +2.76 & \underline{57.23} & +1.34 & 0.913$\times$ \\
 & \textit{Backbone Pool} & 6{,}202 & 46.32 & 45.79 & 46.18 & \textbf{48.42} & +2.10 & \underline{47.36} & +1.03 & 0.807$\times$ \\
\midrule
\rowcolor{ORRowTint}\multicolumn{2}{@{}l}{\textbf{Pooled 3$\times$2 ($G{=}\NumPoolV$)}} & 12{,}404 & 52.53 & 52.30 & 52.53 & \textbf{53.80} & +1.27 & \underline{53.53} & +1.00 & 0.835$\times$ \\
\midrule
\multicolumn{11}{@{}l}{\textbf{Panel B: Equal-Budget Symmetric Zero-ROI Control (Matched Full-Frame Refilling, Identical Fusion)}} \\
\midrule
 & & & \multicolumn{4}{c}{Uniform Refill Control} & \multicolumn{3}{c}{\textbf{OmniRefill (Ours)}} & Refill \\
\cmidrule(lr){4-7}\cmidrule(lr){8-10}
Backbone & Benchmark & $N$ & P1 $\uparrow$ & Raw $\uparrow$ & Fus.\ $\uparrow$ & U-$\Delta$ & Raw $\uparrow$ & Fus.\ $\uparrow$ & Gain $\uparrow$ & Tok \\
\midrule
MiniCPM-o 4.5 & WorldSense & 3{,}168 & 51.64 & 51.20 & 51.48 & -0.16 & \underline{51.89} & \textbf{52.34} & +0.85 & 942/947 \\
MiniCPM-o 4.5 & Video-Holmes & 1{,}837 & 61.35 & 61.24 & 61.24 & -0.11 & \underline{61.40} & \textbf{61.95} & +0.71 & 1133/1141 \\
\textit{MiniCPM Pool} & \textit{WS+VH ($G{=}1{,}930$)} & 5{,}005 & 55.20 & 54.89 & 55.06 & -0.14 & \underline{55.38} & \textbf{55.86} & +0.80 & 1012/1018 \\
Qwen2.5-Omni-7B & Video-Holmes & 1{,}837 & 43.00 & 43.93 & 44.15 & +1.14 & \textbf{44.75} & \underline{44.42} & +0.27 & 2966/3066 \\
\rowcolor{ORRowTint}\textbf{All-3 Sym.\ Pool} & \textbf{3 Cells ($G{=}1{,}930$)} & 6{,}842 & 51.93 & 51.94 & 52.13 & +0.20 & \underline{52.53} & \textbf{52.79} & +0.66 & 1537/1568 \\
\bottomrule
\end{tabular}
\end{table*}

\begin{figure*}[t]
  \centering
  \includegraphics[width=0.92\textwidth]{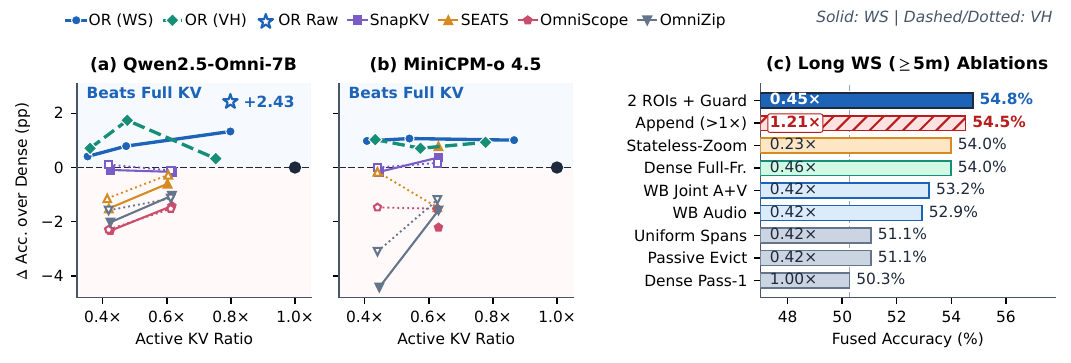}
  \caption{Budget-accuracy Pareto curves on (a) Qwen2.5-Omni-7B and (b) MiniCPM-o 4.5 under sub-$1\times$ caps, with (c) long-video WorldSense ($\ge$5\,min) ablations comparing active reallocation against uniform, stateless, and Append-Only variants.}
  \label{fig:pareto}
\end{figure*}

\subsection{Online Two-Stage Cascade for Thinking MoE}
\label{sec:cascade}

Beyond fixed-pass decoding, thinking models such as Qwen3-Omni-30B-A3B~\cite{qwen3omni} incur heavy latency when generating chain-of-thought (CoT) traces on every clip.
We therefore pair OmniRefill with an \emph{online two-stage entropy cascade} (Online 2D) governed by normalized entropy $\tilde{H}(P) = H(P) / \ln |\mathcal{C}|$ over $|\mathcal{C}| \ge 2$ options.
Confident queries with $\tilde{H}(P_1) \le \tilde{\tau}_{\text{stop}}$ exit early at Stage~1 (STOP), whereas uncertain queries run sub-$1\times$ visual refilling to form $P_{\text{fus}}$.
Only queries remaining above $\tilde{\tau}_{\text{think}}$ then invoke CoT reasoning on the compacted cache.
Split-conformal calibration proofs~\cite{crc} and 24-setting calibration grids appear in App.~\ref{app:conformal}.

\section{Experiments}
\label{sec:exp}

\subsection{Experimental Setup}
\label{sec:setup}

We evaluate three frozen open OLM generations spanning dense, native-interleaved, and sparse MoE designs: MiniCPM-o 4.5~\cite{minicpmo45}, Qwen2.5-Omni-7B~\cite{qwen25omni}, and Qwen3-Omni-30B-A3B~\cite{qwen3omni}.
Our benchmark suite spans \NumPoolQ{} unique queries across \NumPoolV{} videos from WorldSense~\cite{worldsense}, Video-Holmes~\cite{videoholmes}, and 16-frame Daily-Omni~\cite{dailyomni}, with split sizes detailed in Table~\ref{tab:main}.
Unless noted, Pass-1 reads 16 coarse frames with audio, and OmniRefill refills up to $K{\le}3$ spans on frozen weights via greedy scoring with no extra models.

To isolate each design component, we compare against full-KV Dense Pass-1, Passive Eviction with identical audio dropping, and equal-budget Uniform Refill with identical fusion.
We also benchmark four training-free KV compressors at $0.60\times$ and $0.40\times$ caps: SnapKV~\cite{snapkv}, OmniZip-Exact~\cite{omnizip}, OmniScope~\cite{omniscope}, and SEATS~\cite{seats}.
Exact active KV accounting is applied throughout, and paired significance tests for tight-budget and 48-frame comparisons appear in App.\ Tables~\ref{tab:supp_cliff} and~\ref{tab:supp_r040}.
Latency runs on one A100-40GB over 25 clips, 15-min multi-turn on A6000, and Qwen3-30B on $2{\times}$A6000 at $T{=}0.6$, with full logs in App.~\ref{app:conformal}--\ref{app:extended}.

\subsection{Main Results and Equal-Budget Control}
\label{sec:main_results}

Table~\ref{tab:main} Panel~A compares active reallocation against full-KV and passive-pruning baselines across all \NumPoolN{} evaluations.
Passive audio dropping lowers pooled accuracy by $\NumPoolPasDelta$ points, and fusing passive logits merely restores the \NumPoolPasFus\% baseline.
OmniRefill flips this memory-accuracy trade-off positive by reinvesting freed audio slots into localized visual detail.
Using only \NumPoolKV$\times$ mean active KV, it surpasses full-KV Dense by $\NumPoolRawDelta$ points in Raw Pass-2 and $\NumPoolFusDelta$ points after Fusion.
Across the suite, it obeys the memory cap on \NumPoolWithin\% of queries and reaches 100\% on Qwen2.5.

Both architectures benefit across every benchmark, with inverse-entropy fusion playing complementary roles.
On MiniCPM-o 4.5, fusion elevates every split above Raw Pass-2 for a $\NumMcPoolFusDelta$ pooled gain at \NumMcPoolKV$\times$ KV.
On Qwen2.5-Omni-7B, local refilling drives a strong $\NumQPoolRawDelta$ surge at \NumQPoolKV$\times$ KV, while fusion stabilizes logits to keep $\NumQPoolFusDelta$ over Dense.

Panel~B isolates white-box localization from extra frames and two-pass fusion via a symmetric zero-ROI control.
Spreading the same refill budget uniformly fails to help MiniCPM, showing that unguided frames dilute key cues.
White-box saliency instead steers matched or fewer refill tokens to query-relevant moments, beating Uniform Refill across all three cells.
Pooled across \NumUnifAllN{} symmetric queries, localization adds $\NumUnifAllSymDirect$ net points.

\subsection{Comparison with Training-Free KV Compressors}
\label{sec:comp_kv}

\begin{table*}[t]
\centering
\caption{Comparison with training-free KV compressors under matched sub-$1\times$ budgets. $\Delta$ denotes accuracy change relative to Dense Pass-1, ``n/a'' marks unprofiled $0.40\times$ Qwen2.5 latency, and $0.40\times$ passive baselines appear in App.\ Table~\ref{tab:supp_r040}.}
\label{tab:compressors}
\footnotesize
\setlength{\tabcolsep}{5.6pt}
\begin{tabular}{@{}llccccccc@{}}
\toprule
 & & A100 & \multicolumn{3}{c}{Video-Holmes ($N{=}\NumVHN$)} & \multicolumn{3}{c}{WorldSense ($N{=}\NumWSN$)} \\
\cmidrule(lr){4-6}\cmidrule(lr){7-9}
Backbone & Method & Lat.\ (s) $\downarrow$ & KV $\downarrow$ & Acc.\ (\%) $\uparrow$ & $\Delta$ & KV $\downarrow$ & Acc.\ (\%) $\uparrow$ & $\Delta$ \\
\midrule
\multirow{7}{*}{\shortstack[l]{Qwen2.5-\\Omni-7B}} & Dense Pass-1 (16f) & 2.09 & 1.000$\times$ & 43.06 & Ref. & 1.000$\times$ & 44.60 & Ref. \\
 & SEATS (0.60$\times$) & 2.00 & 0.605$\times$ & 42.79 & -0.27 & 0.602$\times$ & 44.00 & -0.60 \\
 & OmniScope (0.60$\times$) & 1.98 & 0.612$\times$ & 41.54 & -1.52 & 0.616$\times$ & 43.18 & -1.42 \\
 & OmniZip-Exact (0.60$\times$) & 1.82 & 0.612$\times$ & 41.92 & -1.14 & 0.616$\times$ & 43.56 & -1.04 \\
 & SnapKV (0.60$\times$) & 2.11 & 0.612$\times$ & 42.95 & -0.11 & 0.616$\times$ & 44.44 & -0.16 \\
\rowcolor{ORRowTint}\cellcolor{white} & \textbf{OmniRefill @ 0.60$\times$ (Fused)} & 3.01 & \underline{0.477$\times$} & \textbf{44.75} & +1.69 & \underline{0.473$\times$} & \textbf{45.39} & +0.79 \\
\rowcolor{ORRowTint}\cellcolor{white} & \textbf{OmniRefill @ 0.40$\times$ (Fused)} & n/a & \textbf{0.360$\times$} & \underline{43.77} & +0.71 & \textbf{0.353$\times$} & \underline{45.01} & +0.41 \\
\midrule
\multirow{7}{*}{\shortstack[l]{MiniCPM-o\\4.5}} & Dense Pass-1 (16f) & 2.05 & 1.000$\times$ & 61.02 & Ref. & 1.000$\times$ & 51.33 & Ref. \\
 & SEATS (0.60$\times$) & 1.81 & 0.626$\times$ & 59.55 & -1.47 & 0.630$\times$ & 52.11 & +0.78 \\
 & OmniScope (0.60$\times$) & 1.90 & 0.627$\times$ & 59.50 & -1.52 & 0.630$\times$ & 49.12 & -2.21 \\
 & OmniZip-Exact (0.60$\times$) & 1.79 & 0.627$\times$ & 59.83 & -1.19 & 0.630$\times$ & 49.75 & -1.58 \\
 & SnapKV (0.60$\times$) & 2.05 & 0.627$\times$ & 61.19 & +0.17 & 0.630$\times$ & 51.70 & +0.37 \\
\rowcolor{ORRowTint}\cellcolor{white} & \textbf{OmniRefill @ 0.60$\times$ (Fused)} & 2.73 & \underline{0.574$\times$} & \underline{61.73} & +0.71 & \underline{0.539$\times$} & \textbf{52.40} & +1.07 \\
\rowcolor{ORRowTint}\cellcolor{white} & \textbf{OmniRefill @ 0.40$\times$ (Fused)} & 2.53 & \textbf{0.433$\times$} & \textbf{62.06} & +1.03 & \textbf{0.407$\times$} & \underline{52.30} & +0.98 \\
\bottomrule
\end{tabular}
\end{table*}

\begin{table*}[t]
\centering
\caption{Component ablations on long WorldSense clips (Panel~A, $\ge$5\,min, $N{=}\NumLongN$) and 30B MoE scaling on $2{\times}$A6000 at $T{=}0.6$ (Panel~B). FF denotes full-frame fallback ROI slots, Think Tok counts mean CoT tokens, and Pass-1 accuracy on VH/DO-200 is 49.5\%/67.0\%.}
\label{tab:ablation_moe}
\footnotesize
\setlength{\tabcolsep}{5.2pt}
\begin{tabular}{@{}lcccccccc@{}}
\toprule
\multicolumn{9}{@{}l}{\textbf{Panel A: Component Ablation on Long WorldSense ($\ge$5\,min, MiniCPM-o 4.5, Dense = \NumLongDense\%, Passive = \NumLongPas\%)}} \\
\midrule
Ablation Variant & Evict & Reuse & Saliency & 2D ROI & Raw (\%) $\uparrow$ & Fused (\%) $\uparrow$ & $\Delta_{\text{Fus}}$ & Active KV $\downarrow$ \\
\midrule
Uniform Refill (no saliency) & \cmark & \cmark & \xmark & \xmark & 52.13 & 51.06 & +0.80 & 0.422$\times$ \\
+ White-Box Audio Saliency & \cmark & \cmark & Audio & \xmark & 51.06 & 52.93 & +2.66 & 0.420$\times$ \\
+ Joint A+V Saliency & \cmark & \cmark & A+V & \xmark & 50.80 & 53.19 & +2.93 & 0.420$\times$ \\
+ Extra Full-Frame Slots & \cmark & \cmark & A+V & Full (+2) & 53.72 & 53.99 & +3.72 & 0.457$\times$ \\
w/o Global KV Reuse (Stateless) & \cmark & \xred & A+V & Full & 49.20 & 53.99 & +3.72 & 0.230$\times$ \\
w/o Audio Eviction (Append-Only) & \xred & \cmark & A+V & Full & 54.52 & \underline{54.52} & +4.26 & \textcolor{ORRed}{1.214$\times$} \\
\rowcolor{ORRowTint}\textbf{Full OmniRefill (2 ROIs + Guard)} & \cmark & \cmark & A+V & \cmark\ (\NumLongGuardFallback\% FF) & 52.13 & \textbf{54.79} & +4.52 & 0.449$\times$ \\
\bottomrule
\end{tabular}

\vspace{4pt}
\setlength{\tabcolsep}{6.4pt}
\begin{tabular}{@{}llccccc@{}}
\toprule
\multicolumn{7}{@{}l}{\textbf{Panel B: Qwen3-Omni-30B-A3B MoE Scaling (Full Video-Holmes Zero-Think \& Real-GPU Online 2D Cascade, 100\% $\le\!1\times$ KV)}} \\
\midrule
Split & Policy ($\tilde{\tau}_{\text{stop}}{=}\tilde{\tau}_{\text{think}}{=}0.25$) & Active KV $\downarrow$ & Think Tok $\downarrow$ & Acc.\ (\%) $\uparrow$ & $\Delta$ & E2E (s) $\downarrow$ \\
\midrule
 & Dense Pass-1 (Full KV) & 1.000$\times$ & 0.0 & 53.73 & Ref. & \textbf{3.23} \\
\rowcolor{ORRowTint}\cellcolor{white}\multirow{-2}{*}{VH Full} & \textbf{OmniRefill Zero-Think (Fused)} & \textbf{0.649$\times$} & 0.0 & \textbf{55.42} & +1.69 & 6.50 \\
\midrule
 & No-Refill Gated-Think (STOP 74.5\%) & 1.000$\times$ & 88.9 & \textbf{55.00} & +5.50 & 20.65 \\
\rowcolor{ORRowTint}\cellcolor{white}\multirow{-2}{*}{VH (200)} & \textbf{Online 2D Cascade (STOP 74.5\%)} & \textbf{0.907$\times$} & \textbf{50.6} & 54.00 & +4.50 & \textbf{14.53} \\
\midrule
 & No-Refill Gated-Think (STOP 79.5\%) & 1.000$\times$ & 64.6 & 71.00 & +4.00 & 16.16 \\
\rowcolor{ORRowTint}\cellcolor{white}\multirow{-2}{*}{DO (200)} & \textbf{Online 2D Cascade (STOP 79.5\%)} & \textbf{0.983$\times$} & \textbf{28.2} & \textbf{71.50} & +4.50 & \textbf{9.33} \\
\bottomrule
\end{tabular}
\end{table*}

Table~\ref{tab:compressors} and Fig.~\ref{fig:pareto}(a,b) compare OmniRefill against four training-free KV compressors across \NumSotaN{} matched-budget evaluations, with $0.40\times$ baselines in App.\ Table~\ref{tab:supp_r040}.
Passive omni-modal pruning trails Dense in at least three $0.60\times$ cells, whereas SnapKV stays close to full KV.
OmniRefill instead surpasses full-KV Dense in every cell under strictly smaller footprints of $0.353\times$--$0.574\times$.
It leads SEATS, OmniScope, and OmniZip-Exact across all twelve $0.60\times$ pairings.
Pooled against SnapKV, it adds \NumSnapSixtyDelta{} points at $0.60\times$.
Under tighter $0.40\times$ caps, it retains a \NumSnapFortyDelta{} point advantage.

The margin widens under extreme compression and denser visual streams in App.\ Table~\ref{tab:supp_cliff}.
At $0.15\times$--$0.30\times$ nominal caps, passive baselines drop up to 11.0 points below Dense.
Unfused OmniRefill instead leads OmniZip-Exact by 7.0--10.5 points at strictly lower active KV.
On denser 48-frame Video-Holmes, OmniRefill lifts accuracy from \NumFortyEightDense\% Dense to \NumFortyEightRaw\% Raw at \NumFortyEightKV$\times$ KV.
Adding 40\% gating raises accuracy further to \NumFortyEightGForty\%, and 32--64 frame sweeps stay ahead across all densities.

\textbf{Latency and Memory Efficiency.}
Running a local refill pass modestly raises single-turn A100 prefill time, shifting MiniCPM from \NumAOneHundDenseBase\,s to 2.53--2.92\,s with near-flat peak VRAM in App.\ Table~\ref{tab:supp_systems}.
In practical multi-frame and multi-turn workloads, however, active compaction yields clear net speedups.
Against \NumAOneHundDenseHigh\,s 32-frame Dense, 16-frame OmniRefill runs \NumAOneHundSpdLow$\times$--\NumAOneHundSpdHigh$\times$ faster at full trigger.
Analytical 40\% gating pushes that speedup further to \NumAOneHundGSpdHigh$\times$.
On 15-minute clips on A6000, reusing Pass-1 saliency accelerates compaction \NumCmpLow$\times$--\NumCmpHigh$\times$ over OmniZip.
Five-turn decoding speeds up by \NumMTMaxSpd$\times$ on MiniCPM and \NumMTQwenSpd$\times$ on Qwen2.5, saving \NumMTQwenVRAMSave\,GB of peak VRAM.

\subsection{Long-Video Ablations and 30B MoE Scaling}
\label{sec:ablation_moe}

\textbf{Long-Video Component Analysis.}
Table~\ref{tab:ablation_moe} Panel~A and Fig.~\ref{fig:pareto}(c) dissect each component on \NumLongN{} long WorldSense clips.
Starting from Uniform Refill at +0.80 points over Dense, adding white-box audio and joint saliency lifts Fused accuracy to \NumLongBaseFus\% and 53.19\%.
Removing cached global KV in the stateless ablation depresses Raw Pass-2 to \NumLongStatelessRaw\%, confirming that retained context anchors local reading before fusion recovers \NumLongStatelessFus\%.
Disabling audio eviction in Append-Only reaches \NumLongAppendFus\% only by breaching the memory ceiling at \NumLongAppendKV$\times$.
Pairing two 2D ROIs with our 3.0\,s temporal guard falls back to full frames on \NumLongGuardFallback\% of ROI slots.
This full configuration reaches \NumLongGuardFus\% accuracy, gaining \NumLongGuardDelta{} points at \NumLongGuardKV$\times$ KV as shown in App.\ Fig.~\ref{fig:supp_case1}.

\textbf{30B Sparse MoE Scaling and Online 2D Cascade.}
Table~\ref{tab:ablation_moe} Panel~B verifies cross-scale generality on the 30B sparse MoE Qwen3-Omni-30B-A3B.
On full Video-Holmes without CoT, OmniRefill lifts accuracy by \NumQThreeVHFullDelta{} points to \NumQThreeVHFullFus\% at \NumQThreeVHFullKV$\times$ KV.
With reasoning enabled, real-GPU Online 2D cascades resolve uncertain clips visually before invoking costly CoT generation.
At matched STOP exit rates, this cuts thinking tokens by \NumQThreeTokCutVH\% on Video-Holmes and \NumQThreeTokCutDO\% on Daily-Omni.
These savings yield \NumQThreeSpdVH$\times$ and \NumQThreeSpdDO$\times$ end-to-end speedups over No-Refill Gated-Think while matching accuracy, illustrated in App.\ Fig.~\ref{fig:supp_case2}.

Separately, offline split-conformal calibration on 200-query Stage-2 splits, distinct from fixed-threshold Online 2D, meets unconditional harm bounds in \NumConfWithinHarm{} settings and \NumConfWithinTrig{} trigger caps.
Zero-shot transfer holds from WorldSense to Video-Holmes in \NumConfWSVH{} tests, whereas reverse shift breaks exchangeability in \NumConfVHWS{} cases in App.~\ref{app:conformal}.

\section{Discussion and Conclusion}
\label{sec:conclusion}

\textbf{Discussion and Future Work.}
Several open engineering and modeling directions naturally extend this framework.
While active compaction accelerates multi-turn decoding and 30B reasoning cascades, single-turn inference still incurs an extra local refill pass that fused sparse-refill kernels can absorb directly at the system level.
In addition, our guarded 2D ROI zooming is validated on long-video frames rather than unified across native resolution pipelines, motivating adaptive spatial cropping paired with temporal guards for broader omni-modal backbones.
Likewise, offline split-conformal calibration holds reliably within benchmarks and under forward transfer, whereas reverse cross-benchmark shifts point toward online adaptive calibration for streaming deployment.

\textbf{Conclusion.}
Our study reveals a simple principle behind unified omni-modal inference: the bottleneck in shared KV caches is not capacity alone, but cross-modal budget misallocation as dense audio crowds out visual attention.
OmniRefill turns this insight into an active strategy, showing that reclaimed memory can be reinvested into localized visual detail rather than merely discarded.
Across three model generations and 30B reasoning cascades, active budget reallocation breaks the traditional compression-accuracy trade-off while reducing multi-turn and reasoning cost.
More broadly, as long-horizon omni-modal streams grow, efficient test-time inference shifts from deciding what to drop toward steering finite cache capacity to the evidence that matters most.

\bibliographystyle{IEEEtran}
\bibliography{refs}

\clearpage
\renewcommand{\dbltopfraction}{0.96}
\renewcommand{\textfraction}{0.05}
\renewcommand{\dblfloatpagefraction}{0.85}
\setcounter{dbltopnumber}{3}
\setcounter{totalnumber}{5}
\setcounter{table}{0}
\setcounter{figure}{0}
\setcounter{equation}{0}
\renewcommand{\thetable}{S\arabic{table}}
\renewcommand{\thefigure}{S\arabic{figure}}
\renewcommand{\theequation}{S\arabic{equation}}
\renewcommand{\theHtable}{SuppTable.\arabic{table}}
\renewcommand{\theHfigure}{SuppFigure.\arabic{figure}}
\renewcommand{\theHequation}{SuppEq.\arabic{equation}}

\appendix

\noindent\textbf{Overview.}
Appendix~\ref{app:conformal} and Table~\ref{tab:supp_conformal} give the split-conformal proof and 24-setting grid.
Appendix~\ref{app:impl} details localization formulas, compaction rules, and the nine-probe matrix in Fig.~\ref{fig:supp_diag_decomp} and Table~\ref{tab:supp_diag}.
Appendix~\ref{app:extended} reports tight-cap cliffs, $0.40\times$ baselines, hardware profiles, and qualitative rescues in Tables~\ref{tab:supp_cliff}--\ref{tab:supp_r040} and Figs.~\ref{fig:supp_cliff}--\ref{fig:supp_case2}.

\section{Split-Conformal Proof and Grid}
\label{app:conformal}

\subsection{Formulation and Finite-Sample Guarantee}
Consider offline Stage-2 selective reasoning on an exchangeable stream $(X_1, Y_1), \dots, (X_{n+1}, Y_{n+1})$.
From Pass-1 option distribution $P_{1,i}$ over $\mathcal{C}$, query $i$ has normalized uncertainty:
\begin{equation}
  u_i = \tilde{H}(P_{1, i}) = \frac{H(P_{1, i})}{\ln |\mathcal{C}|} \in [0, 1].
  \label{eq:supp_u}
\end{equation}
Let $z_i^0, z_i^{\text{think}} \in \{0, 1\}$ denote zero-think fusion and Stage-2 CoT correctness on the compacted cache.
Reasoning harms a query when it flips a correct zero-think answer wrong:
\begin{equation}
  b_i = \mathbb{I}\!\bigl[z_i^0 = 1 \wedge z_i^{\text{think}} = 0\bigr].
  \label{eq:supp_harm}
\end{equation}
Triggering when $u_i > \tau$ incurs non-increasing loss $L_i(\tau) = b_i \mathbb{I}[u_i > \tau]$ and trigger cost $C_i(\tau) = \mathbb{I}[u_i > \tau]$ in $\{0, 1\}$, both zero at $\tau{=}+\infty$.

For harm ceiling $\alpha \in (0, 1)$ and trigger cap $\rho_{\max} \in (0, 1]$, we calibrate two split-conformal thresholds on $\mathcal{D}_{\text{cal}}$ of size $n$ with $\inf \emptyset = +\infty$:
\begin{align}
  \hat{\tau}_{\alpha} &= \inf\Bigl\{\tau : \frac{\sum_{i=1}^{n} L_i(\tau) + 1}{n + 1} \le \alpha\Bigr\},
  \label{eq:supp_tau_alpha} \\
  \hat{\tau}_{\rho} &= \inf\Bigl\{\tau : \frac{\sum_{i=1}^{n} C_i(\tau) + 1}{n + 1} \le \rho_{\max}\Bigr\},
  \label{eq:supp_tau_rho}
\end{align}
and deploy $\hat{\tau}_{\mathrm{conf}} = \max(\hat{\tau}_{\alpha}, \hat{\tau}_{\rho})$.

\begin{proposition}[Finite-Sample Harm and Trigger Control]
If pairs $(u_1, b_1), \dots, (u_{n+1}, b_{n+1})$ are exchangeable under $T{=}0.6$ decoding, then $\hat{\tau}_{\mathrm{conf}} = \max(\hat{\tau}_{\alpha}, \hat{\tau}_{\rho})$ bounds expected harm and trigger rate:
\begin{equation}
  \mathbb{E}\!\bigl[L_{n+1}(\hat{\tau}_{\mathrm{conf}})\bigr] \le \alpha,
  \quad
  \mathbb{E}\!\bigl[C_{n+1}(\hat{\tau}_{\mathrm{conf}})\bigr] \le \rho_{\max}.
  \label{eq:supp_prop}
\end{equation}
\end{proposition}

\begin{proof}
Since $\hat{\tau}_{\mathrm{conf}} \ge \hat{\tau}_{\alpha}$ and $L_{n+1}$ is non-increasing, $L_{n+1}(\hat{\tau}_{\mathrm{conf}}) \le L_{n+1}(\hat{\tau}_{\alpha})$, so $\mathbb{E}[L_{n+1}(\hat{\tau}_{\alpha})] \le \alpha$ suffices.
Let $\tilde{\tau} = \inf\{\tau : \frac{1}{n+1}\sum_{i=1}^{n+1} L_i(\tau) \le \alpha\}$.
As $L_{n+1} \le 1$, any feasible $\tau$ in~\eqref{eq:supp_tau_alpha} is feasible for $\tilde{\tau}$, so $\tilde{\tau} \le \hat{\tau}_{\alpha}$ and $L_{n+1}(\hat{\tau}_{\alpha}) \le L_{n+1}(\tilde{\tau})$.
Given the unordered multiset $\{(u_i, b_i)\}_{i=1}^{n+1}$, $\tilde{\tau}$ is permutation-invariant, so exchangeability gives $\mathbb{E}[L_{n+1}(\tilde{\tau}) \mid \text{multiset}] = \frac{1}{n+1}\sum_{i=1}^{n+1} L_i(\tilde{\tau}) \le \alpha$ by right-continuity.
Taking expectation yields the harm bound; the identical proof on $C_i \in \{0,1\}$ with $\hat{\tau}_{\mathrm{conf}} \ge \hat{\tau}_{\rho}$ yields $\mathbb{E}[C_{n+1}(\hat{\tau}_{\mathrm{conf}})] \le \rho_{\max}$.
\end{proof}

\begin{table*}[t]
\centering
\caption{Complete offline split-conformal risk-control grid ($N{=}200$ per benchmark; 100 random 50/50 splits with $n{=}100$ cal./test; Stage-2 without Stage-1 STOP; red entries exceed $\alpha$ or $\rho_{\max}$).}
\label{tab:supp_conformal}
\footnotesize
\setlength{\tabcolsep}{4.5pt}
\begin{tabular}{@{}llcccccc@{}}
\toprule
Protocol & Setting & $(\alpha, \rho_{\max})$ & $\hat{\tau}_{\text{conf}}$ & Harm $\downarrow$ & $\le\alpha$ & Trigger Rate & Net $\Delta$ (pp) \\
\midrule
Within (100$\times$) & Video-Holmes & (0.03, 0.30) & 0.2599 & 0.0222 & Yes & 0.252 & +2.31 \\
Within (100$\times$) & Video-Holmes & (0.03, 0.40) & 0.2435 & 0.0242 & Yes & 0.264 & +2.18 \\
Within (100$\times$) & Video-Holmes & (0.05, 0.30) & 0.1965 & 0.0271 & Yes & 0.299 & +2.45 \\
Within (100$\times$) & Video-Holmes & (0.05, 0.40) & 0.1085 & 0.0360 & Yes & 0.377 & +2.19 \\
Within (100$\times$) & Video-Holmes & (0.08, 0.30) & 0.1954 & 0.0272 & Yes & 0.300 & +2.44 \\
Within (100$\times$) & Video-Holmes & (0.08, 0.40) & 0.0837 & 0.0380 & Yes & \textcolor{ORRed}{0.401} & +2.23 \\
Within (100$\times$) & WorldSense & (0.03, 0.30) & 0.3885 & 0.0232 & Yes & 0.240 & +0.85 \\
Within (100$\times$) & WorldSense & (0.03, 0.40) & 0.3585 & 0.0282 & Yes & 0.264 & +0.92 \\
Within (100$\times$) & WorldSense & (0.05, 0.30) & 0.3191 & 0.0264 & Yes & 0.291 & +1.16 \\
Within (100$\times$) & WorldSense & (0.05, 0.40) & 0.2318 & 0.0394 & Yes & 0.367 & +1.67 \\
Within (100$\times$) & WorldSense & (0.08, 0.30) & 0.3179 & 0.0264 & Yes & 0.292 & +1.19 \\
Within (100$\times$) & WorldSense & (0.08, 0.40) & 0.2084 & 0.0414 & Yes & 0.390 & +2.12 \\
\midrule
Transfer & WS $\to$ VH & (0.03, 0.30) & 0.3116 & 0.0200 & Yes & 0.210 & +2.00 \\
Transfer & WS $\to$ VH & (0.03, 0.40) & 0.3116 & 0.0200 & Yes & 0.210 & +2.00 \\
Transfer & WS $\to$ VH & (0.05, 0.30) & 0.3026 & 0.0200 & Yes & 0.215 & +2.00 \\
Transfer & WS $\to$ VH & (0.05, 0.40) & 0.2015 & 0.0250 & Yes & 0.290 & +3.00 \\
Transfer & WS $\to$ VH & (0.08, 0.30) & 0.3026 & 0.0200 & Yes & 0.215 & +2.00 \\
Transfer & WS $\to$ VH & (0.08, 0.40) & 0.2015 & 0.0250 & Yes & 0.290 & +3.00 \\
Transfer & VH $\to$ WS (Shift) & (0.03, 0.30) & 0.1931 & 0.0450 & \textcolor{ORRed}{No} & \textcolor{ORRed}{0.415} & +3.00 \\
Transfer & VH $\to$ WS (Shift) & (0.03, 0.40) & 0.1925 & 0.0450 & \textcolor{ORRed}{No} & \textcolor{ORRed}{0.415} & +3.00 \\
Transfer & VH $\to$ WS (Shift) & (0.05, 0.30) & 0.1931 & 0.0450 & Yes & \textcolor{ORRed}{0.415} & +3.00 \\
Transfer & VH $\to$ WS (Shift) & (0.05, 0.40) & 0.0846 & 0.0650 & \textcolor{ORRed}{No} & \textcolor{ORRed}{0.545} & +1.50 \\
Transfer & VH $\to$ WS (Shift) & (0.08, 0.30) & 0.1931 & 0.0450 & Yes & \textcolor{ORRed}{0.415} & +3.00 \\
Transfer & VH $\to$ WS (Shift) & (0.08, 0.40) & 0.0846 & 0.0650 & Yes & \textcolor{ORRed}{0.545} & +1.50 \\
\bottomrule
\end{tabular}
\end{table*}

\subsection{Offline Calibration Grid and Online 2D Cascade}
Table~\ref{tab:supp_conformal} tests offline Stage-2 calibration across 100 splits without Stage-1 STOP, using $u_i{=}\tilde{H}(P_{1,i})$ against zero-think fusion $z_i^0$.
Within-dataset runs satisfy all \NumConfWithinHarm{} harm ceilings and \NumConfWithinTrig{} trigger caps.
The single 0.401 reading at $\rho_{\max}{=}0.40$ reflects Monte Carlo variance around the expectation bound.
WS$\to$VH transfer meets \NumConfWSVH{} targets, whereas reverse shift breaks exchangeability on \NumConfVHWS{} settings.
Online 2D in Table~\ref{tab:ablation_moe} gates Stage-1 on $\tilde{H}(P_1)$ and Stage-2 on $\tilde{H}(P_{\text{fus}})$ at fixed $\tilde{\tau}_{\text{stop}}{=}\tilde{\tau}_{\text{think}}{=}0.25$ and does not inherit Proposition~1.

\section{Exact Equations and Probes}
\label{app:impl}

\subsection{Localization, Compaction, and 3D M-RoPE}
We hook mid-to-deep decoder layers $\ell \in [\lfloor 0.35L \rfloor, \lfloor 0.90L \rfloor)$: layers L12--L31 on MiniCPM-o 4.5, L9--L24 on Qwen2.5-Omni-7B, and L16--L42 on Qwen3-Omni-30B-A3B.
From sink-normalized token scores $s_{\ell,h}(j)$ in Eq.~\eqref{eq:saliency}, each head receives a sharpness weight with exponent $\gamma_{\text{head}}{=}0.35$ for modality $m \in \{A, V\}$:
\begin{equation}
  w_{\ell,h}^{(m)} \propto \Bigl(\sum_{j \in \mathcal{I}_m} s_{\ell,h}(j)\Bigr)\Bigl(1 - \frac{H(\hat{s}_{\ell,h}^{(m)})}{\ln |\mathcal{I}_m|}\Bigr)^{\gamma_{\text{head}}},
  \label{eq:supp_head}
\end{equation}
where $\hat{s}_{\ell,h}^{(m)}$ normalizes $s_{\ell,h}(j)$ over $\mathcal{I}_m$.
Degenerate heads with zero mass or $|\mathcal{I}_m| \le 1$ receive $w_{\ell,h}^{(m)}{=}0$.
Projecting weighted scores onto $N_t{=}\max(4, \lceil\text{duration}\rceil)$ 1-second bins yields densities $p_A(t), p_V(t)$ and confidences $\kappa_m = 1 - H(p_m)/\ln N_t$.
We form discrepancy $\Delta_{A \to V}(t)$ and joint profile $J_{AV}(t)$ with $\lambda{=}0.5$:
\begin{align}
  \Delta_{A \to V}(t) &= \kappa_A p_A(t)\Bigl(1 - \kappa_V \frac{p_V(t)}{\max_{t'} p_V(t') + \varepsilon}\Bigr),
  \label{eq:supp_delta} \\
  J_{AV}(t) &= \kappa_A p_A(t) + \kappa_V p_V(t) + \lambda \Delta_{A \to V}(t).
  \label{eq:supp_jav}
\end{align}
Greedy non-maximum suppression (NMS) picks up to $K{\le}3$ spans using half-width $r \in \{5.0, 6.0\}$\,s and 8.0\,s spacing.

Initial sinks ($n_{\text{sink}}{=}8$) and $\mathcal{I}_S$ stay intact, with $k_A{=}0.25, k_V{=}0.65$ at main $\gamma{=}1.0$.
Long videos use $k_V{=}0.60$.
Matched $0.60\times$ runs keep $k_A{=}0.20$ and $k_V{=}0.45$.
Tighter $0.40\times$ runs keep $k_A{=}0.15$ and $k_V{=}0.30$.
Below $0.30\times$, both scale with $\gamma$ (25\% anchors, 75\% peaks).
At nominal cap $\gamma{=}0.15$ on MiniCPM VH, 3,058.8 Pass-1 tokens compact to 229.2 kept entries.
Adding refill and $B_{\text{query}}$ yields 556.8 active tokens ($0.187\times$), below passive baselines ($0.208\times$).
Span coarse frames drop only below 25\% coverage when refill frames outnumber evicted ones.
For 2D ROIs, $\mathcal{S}_{A \to V}$ averages causal two-hop attention from top-16 audio tokens to visual patches across probed layers.
Spatial maps blend $0.7 \mathcal{S}_V + 0.3 \mathcal{S}_{A \to V}$ after normalization.
Drifts over 3.0\,s fall back to $[0, 0, 1, 1]$ on \NumLongGuardFallback\% of ROI slots.
On 3D M-RoPE, continued prefill starts at cache slot index $B_{\text{keep}}$ and shifts $(t, h, w)$ uniformly past $p_{\max}{+}1$, preserving intra-frame layout and cross-pass order.
Active KV ratio is $N_{\text{active}} / B_{\max}$, and 0.06--0.33 point Pass-1 shifts stem from independent BF16 runs while paired tests share runs.
Default parameters are fixed on the 200-clip diagnostic split and frozen across all main evaluations, with tighter caps scaled proportionally.
On Qwen2.5 VH, removing Table~\ref{tab:main} Panel~A's unguarded ROIs lifts $\gamma{=}1.0$ Fusion from 43.39\% to 44.42\%, explaining the non-monotonic dip.
OmniZip-Exact reproduces matched-budget eviction, OmniZip-Prune times its 15-minute eviction step, and core code will be released upon acceptance.

\subsection{Complete Nine-Probe Diagnostic Matrix}
\begin{figure*}[t]
  \centering
  \includegraphics[width=0.96\textwidth]{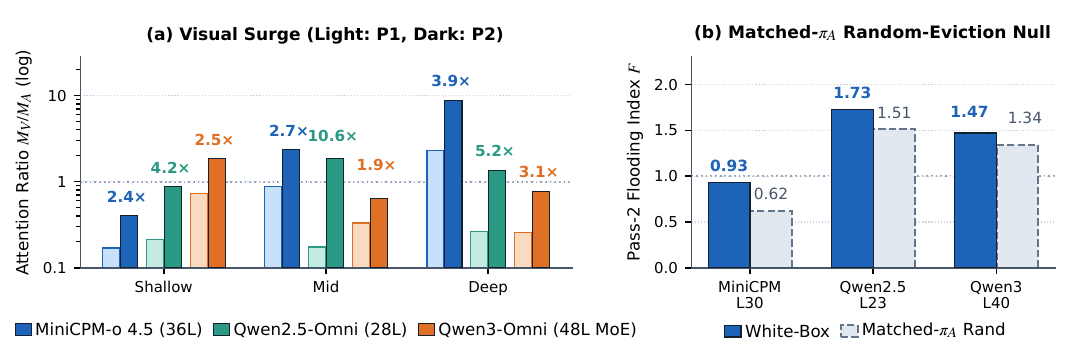}
  \caption{Three-generation white-box mechanism decomposition on Video-Holmes ($N{=}200$). (a) Visual-to-audio attention ratio $M_V/M_A$ rises sharply from Pass-1 to Pass-2 across all nine depth probes. (b) Deep-layer matched-$\pi_A$ random-eviction control confirms that white-box ranking preserves higher audio anchor concentration $F_{\text{WB}} > F_{\text{Rand}}$ across architectures.}
  \label{fig:supp_diag_decomp}
\end{figure*}

Figure~\ref{fig:supp_diag_decomp} and Table~\ref{tab:supp_diag} report all nine probes at the final query readout ($N{=}200$) with the matched-$\pi_A$ random null.
Across all six mid-to-deep probes, per-token log-weight ratio $D{=}\ln(w_A/w_V)$ has moderate medians between $-0.56$ and $+0.69$, ruling out extreme unit-weight dominance.
Every probe shows positive budget shifts $\mathbb{E}[\Delta\ln N] \in [\NumLogNMin, \NumLogNMax]$ and rising absolute $M_V$ in 8/9 probes.
Unit-weight shifts remain negative across all probes, spanning $\mathbb{E}[\Delta\ln w] \in [\NumLogWMin, \NumLogWMax]$.
Here \emph{Surge} divides Pass-2 mean $M_V/M_A$ by Pass-1 mean, log shifts use geometric means, and $F_{\text{WB}} > F_{\text{Rand}}$ holds in all nine probes.

\section{Extended Results and Case Studies}
\label{app:extended}

\subsection{Extreme Cliff, 48-Frame Scaling, and 0.40$\times$ Baselines}
Figure~\ref{fig:supp_cliff}(a) and Table~\ref{tab:supp_cliff} evaluate $0.15\times$--$0.30\times$ nominal caps and 48-frame scaling on MiniCPM-o 4.5.
Passive baselines drop up to 11.0 points under tight caps, whereas unfused OmniRefill logits lead OmniZip-Exact by 7.0--10.5 points across all four caps.
On 48-frame Video-Holmes, gated OmniRefill hits \NumFortyEightGForty\% at \NumFortyEightKV$\times$ KV, adding \NumFortyEightGFortyDelta{} points over Dense.
Table~\ref{tab:supp_cliff} Panel~C confirms gains over 32-frame baselines and 48--64 frame Dense inputs on VH-200 and WS-200, while Table~\ref{tab:supp_r040} details $0.40\times$ baselines.

\subsection{Hardware Profiles and Qualitative Rescues}
\begin{figure*}[b]
  \centering
  \includegraphics[width=0.95\textwidth]{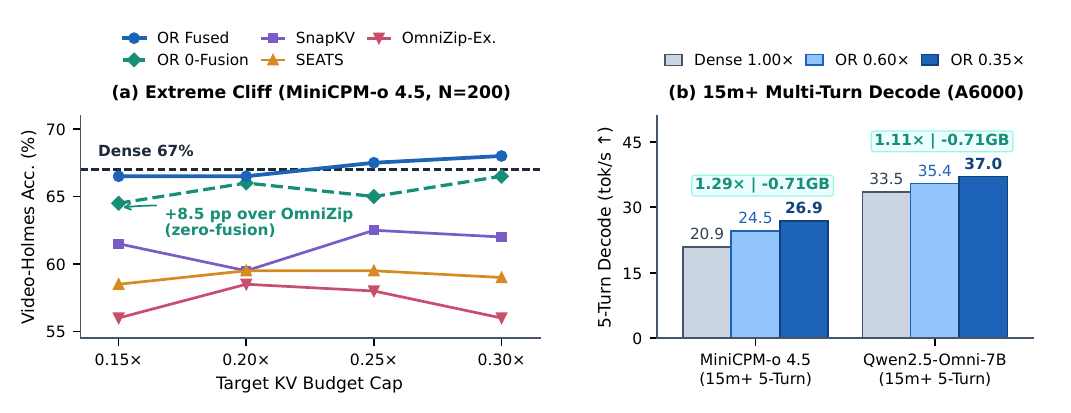}
  \caption{Extended compression and systems profiles. (a) Extreme $0.15\times$--$0.30\times$ caps on MiniCPM-o 4.5 Video-Holmes ($N{=}200$): zero-fusion OmniRefill logits avoid the passive accuracy cliff. (b) Single-A6000 15-minute+ 5-turn decoding throughput and peak VRAM savings relative to full-KV Dense inference.}
  \label{fig:supp_cliff}
\end{figure*}

\begin{figure*}[t]
  \centering
  \includegraphics[width=0.94\textwidth]{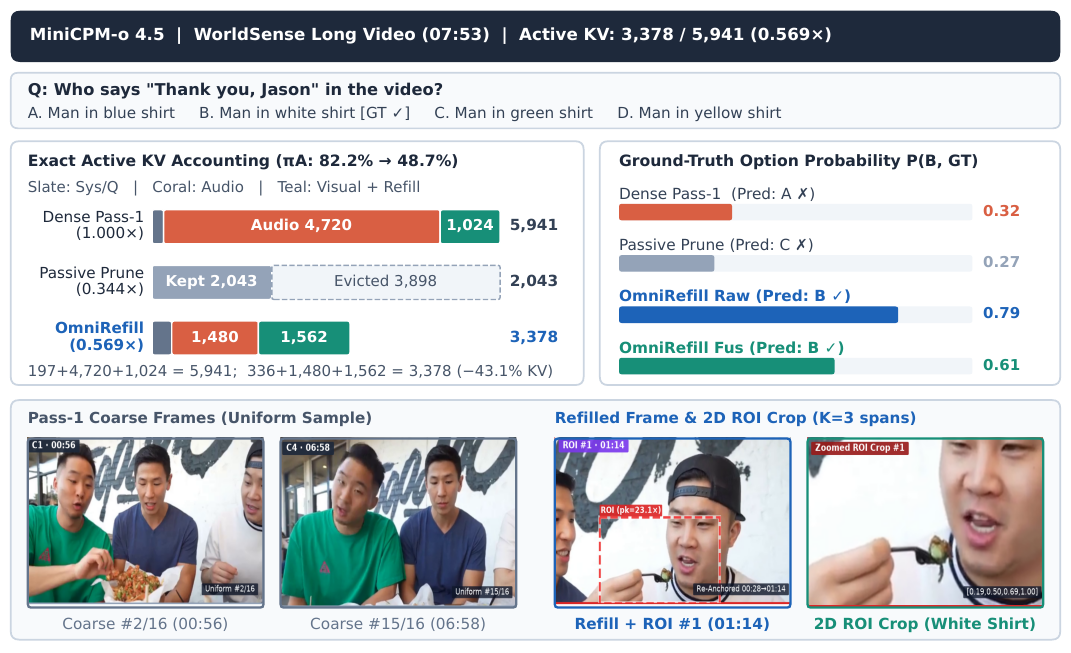}
  \caption{Qualitative Case~1 on MiniCPM-o 4.5 (WorldSense 07:53 video, $K{=}3$ spans, unguarded 2D ROI view). Active reallocation lowers total KV from 5,941 to 3,378 tokens at $0.569\times$, keeping 25\% of Pass-1 audio plus local span audio for 1,480 active audio tokens while adding +538 net visual tokens and rescuing the correct answer.}
  \label{fig:supp_case1}
\end{figure*}

\begin{figure*}[b]
  \centering
  \includegraphics[width=0.75\textwidth]{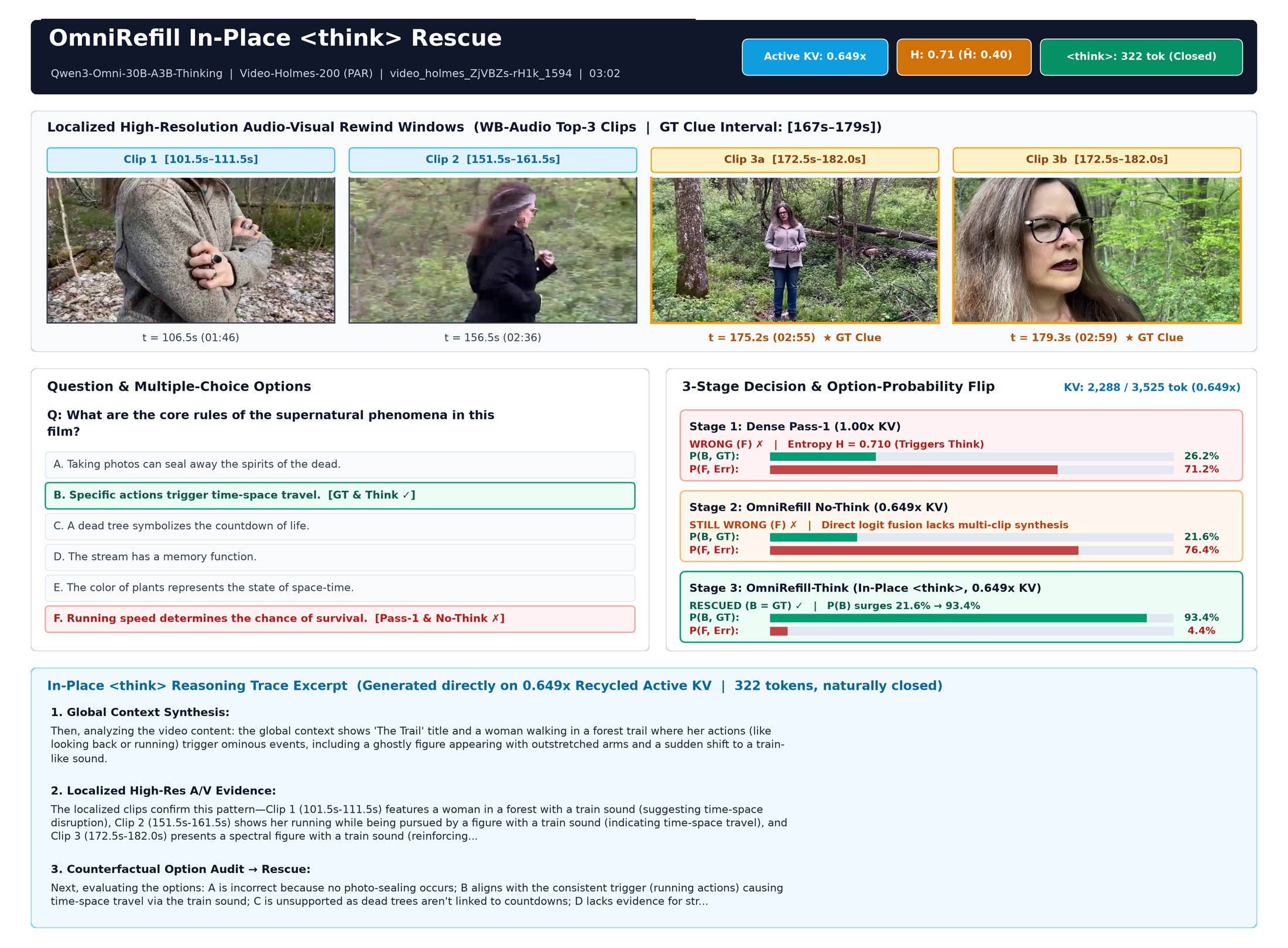}
  \caption{Qualitative Case~2 on Qwen3-Omni-30B-A3B (Video-Holmes, 6 options). High Pass-1 uncertainty $\tilde{H}(P_1){=}0.396 > 0.25$ triggers refilling, and fused uncertainty $\tilde{H}(P_{\text{fus}}){=}0.353 > 0.25$ triggers 322-token in-place \texttt{<think>} reasoning on the $0.649\times$ cache, raising target probability from 21.6\% to 93.4\%.}
  \label{fig:supp_case2}
\end{figure*}

Table~\ref{tab:supp_systems} and Fig.~\ref{fig:supp_cliff}(b) profile single-A100 latency (25 clips) and A6000 5-turn 15-minute+ decoding.
Relative to 32-frame Dense at \NumAOneHundDenseHigh\,s, OmniRefill runs \NumAOneHundSpdLow$\times$--\NumAOneHundSpdHigh$\times$ faster measured.
Analytical 40\% gating raises that speedup to \NumAOneHundGSpdHigh$\times$.
Reusing Pass-1 saliency keeps compaction at 4.2--8.0\,ms.
This cuts latency \NumCmpLow$\times$--\NumCmpHigh$\times$ below OmniZip-Prune.
Five-turn decoding reaches \NumMTMaxSpd$\times$ on MiniCPM and \NumMTQwenSpd$\times$ on Qwen2.5, saving \NumMTQwenVRAMSave\,GB.
Figs.~\ref{fig:supp_case1}--\ref{fig:supp_case2} show $K{=}3$ rescues on a 07:53 WorldSense clip ($0.569\times$) and a 6-option MoE query ($0.649\times$).

\begin{table*}[t]
\centering
\caption{Complete three-generation white-box diagnosis and matched-$\pi_A$ random-eviction null across nine probes on Video-Holmes ($N{=}200$, final query-token readout). Absolute visual mass $M_V$ rises from Pass-1 to Pass-2 in 8/9 probes (every middle and deep layer).}
\label{tab:supp_diag}
\footnotesize
\setlength{\tabcolsep}{3.0pt}
\begin{tabular}{@{}llccccccc@{}}
\toprule
Backbone & Probe & $\pi_A$ (P1$\to$P2) & $\rho_{AV}$ (P1$\to$P2) & $F$ (P1$\to$P2) & Surge & $\Delta\ln N / \Delta\ln w$ & $F_{\text{WB}} / F_{\text{Rand}}$ & $M_V$ (P1$\to$P2 / Rand) \\
\midrule
\multirow{3}{*}{MiniCPM (36L)} & L5 & 61.9$\to$29.7\% & 85.9$\to$71.7\% & 1.42$\to$2.42 & \textbf{2.38$\times$} & +1.36/-0.43 & 2.42/2.40 & 0.0044$\to$0.0050/0.0050 \\
 & L18 & 61.9$\to$29.7\% & 58.0$\to$34.9\% & 0.94$\to$1.18 & \textbf{2.66$\times$} & +1.36/-0.34 & 1.18/0.93 & 0.0655$\to$0.0917/0.0893 \\
 & L30 & 61.9$\to$29.7\% & 47.5$\to$27.5\% & 0.76$\to$0.93 & \textbf{3.85$\times$} & +1.36/-0.24 & 0.93/0.62 & 0.1466$\to$0.2038/0.1982 \\
\midrule
\multirow{3}{*}{Qwen2.5 (28L)} & L4 & 77.8$\to$26.0\% & 83.0$\to$55.4\% & 1.08$\to$2.15 & \textbf{4.15$\times$} & +2.36/-0.93 & 2.15/1.93 & 0.0100$\to$0.0149/0.0173 \\
 & L14 & 77.8$\to$26.0\% & 85.4$\to$37.2\% & 1.11$\to$1.43 & \textbf{10.60$\times$} & +2.36/-0.01 & 1.43/1.41 & 0.0052$\to$0.0181/0.0190 \\
 & L23 & 77.8$\to$26.0\% & 80.0$\to$44.7\% & 1.03$\to$1.73 & \textbf{5.17$\times$} & +2.36/-0.68 & 1.73/1.51 & 0.0084$\to$0.0171/0.0175 \\
\midrule
\multirow{3}{*}{Qwen3 (48L)} & L7 & 68.0$\to$39.2\% & 58.8$\to$36.7\% & 0.89$\to$0.94 & \textbf{2.54$\times$} & +1.23/-0.30 & 0.94/0.85 & 0.0130$\to$0.0123/0.0124 \\
 & L24 & 68.0$\to$39.2\% & 75.4$\to$61.8\% & 1.13$\to$1.59 & \textbf{1.94$\times$} & +1.23/-0.58 & 1.59/1.43 & 0.0078$\to$0.0083/0.0091 \\
 & L40 & 68.0$\to$39.2\% & 80.6$\to$57.6\% & 1.20$\to$1.47 & \textbf{3.05$\times$} & +1.23/-0.04 & 1.47/1.34 & 0.0093$\to$0.0147/0.0154 \\
\bottomrule
\end{tabular}
\end{table*}

\begin{table*}[t]
\centering
\caption{Extreme KV compression cliff ($0.15\times$--$0.30\times$ nominal multimodal targets, unfused Pass-2 logits on Video-Holmes, $N{=}200$, Dense=67.00\%; actual KV includes immutable query suffixes), 48-frame scaling ($N{=}1{,}837$), and 32--64 frame sweeps ($N{=}200$) on MiniCPM-o 4.5.}
\label{tab:supp_cliff}
\footnotesize
\setlength{\tabcolsep}{4.6pt}
\begin{tabular}{@{}lccccccc@{}}
\toprule
\multicolumn{8}{@{}l}{\textbf{Panel A: Extreme Compression Cliff (Unfused Pass-2 Logits with Single-Pass Baselines, Paired $p$ in Parentheses)}} \\
\midrule
Nom.\ Cap & OR KV $\downarrow$ & OR Logit $\uparrow$ & Base KV & OmniZip-Ex.\ ($p$) & SEATS ($p$) & SnapKV ($p$) & OR Fused \\
\midrule
0.15$\times$ & \textbf{0.187$\times$} & \textbf{64.50} & 0.208$\times$ & 56.00 (0.0186) & 58.50 (0.0884) & 61.50 (0.4050) & 66.50 \\
0.20$\times$ & \textbf{0.231$\times$} & \textbf{66.00} & 0.254$\times$ & 58.50 (0.0275) & 59.50 (0.0410) & 59.50 (0.0351) & 66.50 \\
0.25$\times$ & \textbf{0.276$\times$} & \textbf{65.00} & 0.301$\times$ & 58.00 (0.0436) & 59.50 (0.0801) & 62.50 (0.4869) & 67.50 \\
0.30$\times$ & \textbf{0.317$\times$} & \textbf{66.50} & 0.348$\times$ & 56.00 (0.0019) & 59.00 (0.0167) & 62.00 (0.1755) & 68.00 \\
\midrule
\multicolumn{8}{@{}l}{\textbf{Panel B: 48-Frame High-FPS Scaling on MiniCPM-o 4.5 Video-Holmes ($N{=}1{,}837$, Anchored to Dense-48f)}} \\
\midrule
Configuration & KV (48f) & KV (16f) & Acc.\ (\%) $\uparrow$ & $\Delta_{48\text{f}}$ & $p$ & $\Delta_{16\text{f}}$ & Gating \\
\midrule
Dense Pass-1 (48f) & 1.000$\times$ & 1.69$\times$ & 62.33 & Ref. & Ref. & +1.31 & None \\
OmniRefill-48f Raw & \textbf{0.742$\times$} & 1.31$\times$ & 63.91 & +1.58 & 0.0571 & +2.89 & 100\% \\
\rowcolor{ORRowTint}OmniRefill-48f G40 & \textbf{0.742$\times$} & 1.31$\times$ & \textbf{64.24} & \textbf{+1.91} & 0.0083 & \textbf{+3.21} & 40\% quant. \\
\midrule
\multicolumn{8}{@{}l}{\textbf{Panel C: High-FPS Scaling \& 32-Frame Matched Baselines on MiniCPM-o 4.5 (VH-200 \& WS-200, $N{=}200$; Paired $p$ in Parentheses)}} \\
\midrule
Split / FPS & Dense & OmniZip ($0.60\times$) & SnapKV ($0.60\times$) & OR Fused $\uparrow$ & $\Delta_{\text{Dense}}$ & OR KV $\downarrow$ & Base KV \\
\midrule
\rowcolor{ORRowTint}VH-200 (32f) & 66.00 & 59.00 (0.0015) & 62.00 (0.0525) & \textbf{67.00} & \textbf{+1.00} & \textbf{0.764$\times$} & 0.626$\times$ \\
VH-200 (48f) & 64.50 & n/a & n/a & \textbf{65.00} & \textbf{+0.50} & \textbf{0.744$\times$} & n/a \\
VH-200 (64f) & 66.50 & n/a & n/a & \textbf{67.50} & \textbf{+1.00} & \textbf{0.730$\times$} & n/a \\
\rowcolor{ORRowTint}WS-200 (32f) & 51.00 & 51.50 (0.3771) & 52.00 (0.3593) & \textbf{54.50} & \textbf{+3.50} & \textbf{0.713$\times$} & 0.621$\times$ \\
WS-200 (48f) & 55.50 & n/a & n/a & \textbf{57.00} & \textbf{+1.50} & \textbf{0.697$\times$} & n/a \\
WS-200 (64f) & 55.50 & n/a & n/a & \textbf{58.50} & \textbf{+3.00} & \textbf{0.687$\times$} & n/a \\
\bottomrule
\end{tabular}
\end{table*}

\begin{table*}[t]
\centering
\caption{Hardware latency, memory, and 15-minute multi-turn decode efficiency on single A100-40GB (Panel~A) and single RTX A6000 (Panel~B).}
\label{tab:supp_systems}
\footnotesize
\setlength{\tabcolsep}{4.8pt}
\begin{tabular}{@{}lccccc@{}}
\toprule
\multicolumn{6}{@{}l}{\textbf{Panel A: Single-A100 End-to-End Latency Anchored to 32-Frame Dense (MiniCPM-o 4.5, 25 Videos, Mean 198.1\,s)}} \\
\midrule
Configuration & E2E Latency (s) $\downarrow$ & Speedup (32f) $\uparrow$ & Active KV Tokens & KV (32f) $\downarrow$ & Peak VRAM (GB) \\
\midrule
Dense 32f (Full KV Ref.) & 3.14$_{\pm 0.49}$ & 1.00$\times$ & 4{,}278 & 1.000$\times$ & 19.79 \\
Dense 16f (Pass-1 Only) & 2.05$_{\pm 0.30}$ & 1.53$\times$ & 3{,}195 & 0.747$\times$ & 19.70 \\
\rowcolor{ORRowTint}OmniRefill 16f @ 0.40$\times$ (G40 analyt.) & 2.24$_{\pm 0.45}$ & 1.40$\times$ & 2{,}466 & 0.577$\times$ & 20.26 \\
OmniRefill 16f @ 0.60$\times$ (G40 analyt.) & 2.32$_{\pm 0.52}$ & 1.35$\times$ & 2{,}636 & 0.616$\times$ & 20.29 \\
\rowcolor{ORRowTint}OmniRefill 16f @ 0.40$\times$ (100\% measured) & 2.53$_{\pm 0.48}$ & 1.24$\times$ & 1{,}372 & 0.321$\times$ & 20.26 \\
OmniRefill 16f @ 0.60$\times$ (100\% measured) & 2.73$_{\pm 0.52}$ & 1.15$\times$ & 1{,}798 & 0.420$\times$ & 20.29 \\
OmniRefill 16f @ 1.00$\times$ (100\% measured) & 2.92$_{\pm 0.43}$ & 1.08$\times$ & 2{,}301 & 0.538$\times$ & 20.33 \\
\midrule
\multicolumn{6}{@{}l}{\textbf{Panel B: Single-A6000 15-Minute+ In-Place Compaction \& 5-Turn Decode (256-Token Generation)}} \\
\midrule
Backbone / Setting & Compact (ms) $\downarrow$ & 5-Turn TPOT (ms) $\downarrow$ & Throughput (tok/s) $\uparrow$ & Speedup $\uparrow$ & Peak VRAM (GB) $\downarrow$ \\
\midrule
MiniCPM-o 4.5 Dense (1.00$\times$) & n/a & 47.88 & 20.88 & 1.000$\times$ & 19.05 \\
MiniCPM-o 4.5 OmniZip-Prune & 39.4 & n/a & n/a & n/a & n/a \\
MiniCPM-o 4.5 OmniRefill (0.60$\times$) & 3.9 & 40.83 & 24.49 & 1.173$\times$ & 18.61 \\
\rowcolor{ORRowTint}MiniCPM-o 4.5 OmniRefill (0.35$\times$) & \textbf{4.2} & \textbf{37.23} & \textbf{26.86} & \textbf{1.286$\times$} & \textbf{18.34} \\
Qwen2.5-Omni-7B Dense (1.00$\times$) & n/a & 29.83 & 33.52 & 1.000$\times$ & 18.64 \\
Qwen2.5-Omni-7B OmniZip-Prune & 51.1 & n/a & n/a & n/a & n/a \\
Qwen2.5-Omni-7B OmniRefill (0.60$\times$) & 8.0 & 28.23 & 35.43 & 1.057$\times$ & 18.20 \\
\rowcolor{ORRowTint}Qwen2.5-Omni-7B OmniRefill (0.35$\times$) & \textbf{8.0} & \textbf{27.01} & \textbf{37.03} & \textbf{1.105$\times$} & \textbf{17.93} \\
\bottomrule
\end{tabular}
\end{table*}

\begin{table*}[t]
\centering
\caption{Matched-budget $0.40\times$ baseline results supporting Table~\ref{tab:compressors} and Fig.~\ref{fig:pareto}(a,b) (Accuracy \% $\uparrow$; $\Delta_{\text{OR}}$ reports OmniRefill Fused gain over each baseline with paired McNemar $p$ in parentheses; n/a marks baselines not evaluated on MiniCPM WorldSense at $0.40\times$).}
\label{tab:supp_r040}
\footnotesize
\setlength{\tabcolsep}{4.0pt}
\begin{tabular}{@{}llcccccc@{}}
\toprule
 & & \multicolumn{3}{c}{Video-Holmes ($N{=}\NumVHN$)} & \multicolumn{3}{c}{WorldSense ($N{=}\NumWSN$)} \\
\cmidrule(lr){3-5}\cmidrule(lr){6-8}
Backbone & Method ($0.40\times$ Target) & KV $\downarrow$ & Acc.\ $\uparrow$ & $\Delta_{\text{OR}}$ ($p$) & KV $\downarrow$ & Acc.\ $\uparrow$ & $\Delta_{\text{OR}}$ ($p$) \\
\midrule
\multirow{5}{*}{\shortstack[l]{Qwen2.5-\\Omni-7B}} & SEATS (0.40$\times$) & 0.414$\times$ & 41.92 & +1.85 (0.0112) & 0.419$\times$ & 43.09 & +1.93 ($<\!10^{-3}$) \\
 & OmniScope (0.40$\times$) & 0.418$\times$ & 40.77 & +2.99 ($<\!10^{-3}$) & 0.424$\times$ & 42.27 & +2.75 ($<\!10^{-4}$) \\
 & OmniZip-Exact (0.40$\times$) & 0.418$\times$ & 41.48 & +2.29 (0.0027) & 0.424$\times$ & 42.58 & +2.43 ($<\!10^{-4}$) \\
 & SnapKV (0.40$\times$) & 0.418$\times$ & 43.17 & +0.60 (0.3382) & 0.424$\times$ & 44.51 & +0.51 (0.3226) \\
\rowcolor{ORRowTint}\cellcolor{white} & \textbf{OmniRefill @ 0.40$\times$ (Fused)} & \textbf{0.360$\times$} & \textbf{43.77} & Ref. & \textbf{0.353$\times$} & \textbf{45.01} & Ref. \\
\midrule
\multirow{5}{*}{\shortstack[l]{MiniCPM-o\\4.5}} & SEATS (0.40$\times$) & 0.440$\times$ & 60.86 & +1.20 (0.1132) & n/a & n/a & n/a \\
 & OmniScope (0.40$\times$) & 0.440$\times$ & 59.55 & +2.50 (0.0030) & n/a & n/a & n/a \\
 & OmniZip-Exact (0.40$\times$) & 0.440$\times$ & 57.92 & +4.14 ($<\!10^{-4}$) & 0.446$\times$ & 46.91 & +5.40 ($<\!10^{-4}$) \\
 & SnapKV (0.40$\times$) & 0.440$\times$ & 61.02 & +1.03 (0.0344) & 0.445$\times$ & 51.17 & +1.14 (0.0136) \\
\rowcolor{ORRowTint}\cellcolor{white} & \textbf{OmniRefill @ 0.40$\times$ (Fused)} & \textbf{0.433$\times$} & \textbf{62.06} & Ref. & \textbf{0.407$\times$} & \textbf{52.30} & Ref. \\
\bottomrule
\end{tabular}
\end{table*}

\clearpage

\end{document}